\documentclass[aps,pre,floats,floatfix,superscriptaddress,twocolumn,final]{revtex4-2} %,superscriptaddress
\usepackage{graphicx}
\usepackage{dcolumn,bm,float}
\usepackage{amssymb,amsmath,amsfonts}
\usepackage{adjustbox}
\usepackage{color,url}
\usepackage[usenames,dvipsnames]{xcolor}
\usepackage{ragged2e}
\usepackage{booktabs}
\usepackage[percent]{overpic}
\usepackage{enumitem}
\usepackage{makecell}
\usepackage[hidelinks]{hyperref}
\usepackage{siunitx}
\usepackage{xcolor}
\usepackage{calc}
\newcommand{\rng}[1]{\hspace{-0em}{\footnotesize\textcolor{gray}{(#1)}}}
\hypersetup{colorlinks=false,
    linkcolor=black,
    citecolor=black,
    urlcolor=black,
    pdftitle={The lossy map equation},
    pdfauthor={Maja Lindström}
}
\usepackage{xurl}
\usepackage{comment}
\usepackage[capitalise]{cleveref}
\usepackage{orcidlink}
\crefname{section}{Sec.}{Sections}
\crefname{Section}{Sec.}{Sections}

\setcitestyle{numbers,super,comma,sort&compress}

\makeatletter
\newcommand*{\balancecolsandclearpage}{%
  \close@column@grid
  \cleardoublepage
}
\makeatother

\usepackage{xcolor}
\usepackage{calc}

\newcommand{\z}{\phantom{0}}
\newcommand{\cell}[3]{#1\makebox[\widthof{\rng{#3}}][l]{\ifx\relax#2\relax\else\rng{#2}\fi}}

\newcommand{\cA}[2]{\cell{#1}{#2}{22--28}}
\newcommand{\cB}[2]{\cell{#1}{#2}{12--17}}
\newcommand{\cC}[2]{\cell{#1}{#2}{194--200}}
\newcommand{\cD}[2]{\cell{#1}{#2}{0--33}}
\newcommand{\cE}[2]{\cell{#1}{#2}{198--200}}
\newcommand{\cF}[2]{\cell{#1}{#2}{0--46}}

\newcommand{\pA}[2]{\cell{#1}{#2}{0.55--1.00}}
\newcommand{\pB}[2]{\cell{#1}{#2}{0.00--1.00}}
\newcommand{\pC}[2]{\cell{#1}{#2}{0--100}}
\newcommand{\pD}[2]{\cell{#1}{#2}{0.00--1.00}}
\newcommand{\pE}[2]{\cell{#1}{#2}{$-$0.03--0.63}}
\newcommand{\pF}[2]{\cell{#1}{#2}{95--100}}

\usepackage{helvet}

\usepackage{booktabs}
\usepackage{tabularx}
\newcolumntype{Y}{>{\raggedleft\arraybackslash}X}

\usepackage{tikz}
\usepackage{siunitx}
\begin{document}

\title{Lossy compression of network flows retains essential community structure}
\author{Maja Lindstr\"om\,\orcidlink{0009-0009-9224-4646}}
\email{maja.lindstrom@umu.se}
\affiliation{Department of Computing Science, MIT-huset, Ume{\aa} University, SE-901 87 Ume{\aa}, Sweden}
\affiliation{Integrated Science Lab, Department of Physics, Ume{\aa} University, SE-901 87 Ume{\aa}, Sweden}
\affiliation{Siftlab AB, D{\"o}belnsgatan 12, SE-113 58 Stockholm, Sweden}

\author{Tommy L{\"o}fstedt\,\orcidlink{0000-0001-7119-7646}}
\affiliation{Department of Computing Science, MIT-huset, Ume{\aa} University, SE-901 87 Ume{\aa}, Sweden}

\author{Martin Rosvall\,\orcidlink{0000-0002-7181-9940}}
\affiliation{Integrated Science Lab, Department of Physics, Ume{\aa} University, SE-901 87 Ume{\aa}, Sweden}
\affiliation{Siftlab AB, D{\"o}belnsgatan 12, SE-113 58 Stockholm, Sweden}

\begin{abstract}
Networks built from imperfect data record both how a system is organized and how the data were collected. Standard community detection methods nevertheless assign every node to a module, forcing weakly connected nodes into modules based on noise rather than structure. We introduce the lossy map equation, in which modules name their nodes only when the names keep enough information about the flow to justify the length they add to the description, and otherwise leave them unresolved. Using rate--distortion theory, we let a single parameter set this trade-off and decides which regions of the network are resolved. In synthetic networks, the lossy map equation recovers intact communities and leaves planted noise and incompletely observed communities unresolved, whereas standard methods fragment or merge them. In a systematically measured protein interaction network, it leaves sparsely connected rather than less-studied genes unresolved, and the modules it resolves replicate across random halves of the links better than those of other methods. These results show that lossy compression of network flows retains essential community structure in imperfect network data.
\end{abstract}

\maketitle

\section{Introduction}
To explain biological organization and function, researchers build networks from measured interactions between proteins. These data are often incomplete, noisy, or biased~\cite{guimera2009missing,newman2018network}.
For example, high-throughput experiments test millions of protein pairs~\cite{luck2020}, but miss many real interactions and report others that never occur in living cells~\cite{venkatesan2009empirical,choi2019maximizing}. In contrast, small-scale studies of selected proteins can confirm interactions through complementary experiments, but researchers prioritize cancer-associated proteins over proteins without known links to disease~\cite{luck2020,blumenthal2024emergence}. Networks built from such data therefore record both how biological systems are organized and how the data were measured and collected.

To comprehend these networks, researchers simplify them with community detection methods that assign every node to one or more modules~\cite{fortunato2016community}. Community detection works well in dense regions, where the methods identify reliable modules. Sparse regions are more difficult: Some methods fragment them into many small modules~\cite{lancichinetti2009community,schaub2012markov,smiljanic2021mapping, lindstrom2025compressing} and others merge them with dense regions~\cite{fortunato2007resolution,peixoto2013parsimonious,kawamoto2015estimating}.
%The decomposition then mixes reliable modules with fragments or contains inflated modules.
The resulting modules are therefore a mix of reliable modules and small fragments, or are inflated by the sparse regions they absorb.
The methods thus impose structure that the data do not support.

Researchers must decide which modules to leave out or treat as inflated by additional methods. Significance tests~\cite{lancichinetti2010statistical,lancichinetti2011finding,kojaku2018generalised,yanchenko2021generalized} or significant cluster techniques~\cite{rosvall2010mapping} can be applied as additional steps, but they require choosing a null model or a cut-off threshold. In practice, researchers often inspect the results and drop modules below an arbitrary size~\cite{choobdar2019assessment,park2024well}. Inflated modules are harder to handle manually and can distort downstream analyses. In either case, one method defines the modules, and another decides what to leave out. These challenges raise a fundamental question for mapping biological systems: Which modules reflect how the system is organized, and which merely reflect how the data were collected?

Cartographers face a similar question whenever they make a map: which structures to show and which to leave out. This question inspired the map equation~\cite{rosvall2008maps}, which uses compression to decide which modular structures to highlight in network flows. It gives each module a unique name and reuses node names from one module to the next, as cities reuse street names. The description becomes shorter and still differentiates every node the flow visits. A map can simplify further and mark every street in a city with the same symbol. In a network, the corresponding simplification lets modules leave their nodes unresolved. The description then records when the flow enters and leaves such a module but no longer where it moves inside. This compression is lossy, and rate--distortion theory quantifies the trade-off between the length of the description and the information it loses~\cite{shannon1948mathematical,cover2006elements}.

Here we show that lossy compression of network flows retains essential community structure and leaves the nodes in sparse regions unresolved. We introduce the lossy map equation, in which a module either resolves its nodes by naming each of them---as in the standard map equation---or leaves them unresolved under one shared name. Resolving nodes keeps information about where the flow goes but lengthens the description, whereas leaving them unresolved shortens the description but loses that information. A module resolves its nodes only when their names keep enough information about the flow to justify the length they add. A single parameter $\lambda$ sets this trade-off, much as exporting a JPEG image at a chosen quality setting decides how much detail the file keeps. At high values of $\lambda$, the lossy map equation resolves every node, as the standard map equation does. At lower values of $\lambda$ , sparse regions fade like fine details in a compressed image, and only the densely connected modules stay resolved. These modules retain the essential community structure.

We derive a rule that selects $\lambda$ from the network itself, adapt the search algorithm Infomap to optimize the lossy map equation, and test it on synthetic benchmark networks and protein interaction networks. Compared with standard community detection methods, the lossy map equation handles incomplete, noisy, and biased network data more reliably. In the synthetic networks, it resolves the regions where the planted modules can be recovered and leaves the rest unresolved. When we split the links of a protein interaction network at random into two halves, the lossy map equation resolves largely the same modules in both halves.

\section{The Map Equation}
\label{sec:mapeq}

The map equation is an information-theoretic objective function for community detection that measures how concisely the trajectory of a random walk can be described on a network~\cite{rosvall2008maps, rosvall2009map, smiljanic2026community}. It exploits the intuition that if a random walk spends long periods of time within groups of nodes and only occasionally moves between them, then the trajectory can be compressed by using separate codebooks for different such groups. Communities are therefore identified as node partitions that minimize the average description length of the random walk.

We consider an undirected, weighted, connected network with node set $V$ and link weights $w_{\alpha\beta} = w_{\beta\alpha}$, where $w_{\alpha\beta} > 0$ if nodes $\alpha$ and $\beta$ are linked and $w_{\alpha\beta} = 0$ otherwise. A random walker at node $\alpha$ moves to node $\beta$ with transition probability $T_{\alpha\beta} = w_{\alpha\beta}/s_\alpha$, where $s_\alpha = \sum_\beta w_{\alpha\beta}$ is the strength of node $\alpha$. The stationary distribution of the walk is $p_\alpha = s_\alpha / \sum_\beta s_\beta$. We call $p_\alpha$ the visit rate of node $\alpha$, the fraction of steps that the walker spends at $\alpha$.

A partition $M = \{M_1, \ldots, M_m\}$ divides the nodes into $m$ modules, which are nonempty, pairwise disjoint subsets of $V$ whose union is $V$. We write $\alpha \in i$ for $\alpha \in M_i$. The exit rate of module $i$,
\begin{equation}
    q_i = \sum_{\alpha \in i} \sum_{\beta \notin i} p_\alpha T_{\alpha\beta},
\end{equation}
is the fraction of steps in which the walker leaves module $i$, and $q = \sum_i q_i$ is the fraction of steps in which it moves between modules. Visit rates and exit rates are thus both rates per step.

The map equation describes the walk with one index codebook and one module codebook for each module. A codebook is a set of codewords, one for each event it encodes, and each codeword has a probability, the frequency of its event relative to how often the codebook is used. A sender encodes the walk as a sequence of codewords, and a receiver, or decoder, who knows the codebooks reconstructs the walk from that sequence. For a probability distribution $\mathcal{X}$ over the codewords, the entropy $H(\mathcal{X}) = -\sum_x \mathcal{X}(x) \log_2 \mathcal{X}(x)$ is a lower bound, in bits, on the average codeword length, which can be approached arbitrarily closely~\cite{shannon1948mathematical}. We use this entropy as the code length of the codebook.

The index codebook has one codeword for each module, used when the walker enters that module. In an undirected network, the walker enters a module as often as it leaves it, so the index codebook is used at rate $q$, and its codeword probabilities form a distribution over the modules $\{1, \ldots, m\}$,
\begin{equation}
    \mathcal{Q}(i) = \frac{q_i}{q}.
\end{equation}
The module codebook of module $i$ has one codeword for each node in the module and one exit codeword. It is used at rate $p^{i}_{\circlearrowright} = q_i + \sum_{\alpha \in i} p_\alpha$, and its codeword probabilities form a distribution over the nodes of the module and the exit, that is, over the set $M_i \cup \{\mathrm{exit}\}$,
\begin{equation}
    \mathcal{P}^{i}(\alpha) = \frac{p_\alpha}{p^{i}_{\circlearrowright}} \ \text{for} \ \alpha \in M_i, \quad \text{and} \quad \mathcal{P}^{i}(\mathrm{exit}) = \frac{q_i}{p^{i}_{\circlearrowright}},
    \label{eq:module-dist}
\end{equation}
which sums to one. Weighting the entropy of each codebook's distribution by how often the codebook is used gives the average description length per step, the two-level map equation
\begin{equation}\label{eq:mapeq}
    L_{\mathrm{full}}(M) = q\,H(\mathcal{Q}) + \sum_i p^{i}_{\circlearrowright}\,H(\mathcal{P}^{i}).
\end{equation}

When all nodes belong to a single module, there are no module exits to encode, and the map equation reduces to the one-level code length
\begin{equation}
    L_1 = -\sum_\alpha p_\alpha \log_2 p_\alpha,
    \label{eq:one-level}
\end{equation}
the entropy of the stationary visit rates. It serves as a baseline, and a partition reveals community structure when $L_{\mathrm{full}}(M) < L_1$.

\section{The lossy map equation}

The standard map equation describes a random walk losslessly, since every node has its own codeword. The lossy map equation also allows unresolved modules, in which all nodes share a single visit codeword. A decoder can then tell that the walker is inside an unresolved module, but not which of its nodes it visits, so the description loses information about the walk. We say that a resolved module names each of its nodes, while an unresolved module leaves them unnamed.

The module codebook of an unresolved module then has only two codewords, one for visiting the module and one for exiting it. We call it the binary codebook of module $i$, to distinguish it from the module codebook of a resolved module, which has one codeword for each node. It is used at the same rate $p^{i}_{\circlearrowright} = q_i + p^{\mathrm{vis}}_i$ as before, where $p^{\mathrm{vis}}_i = \sum_{\alpha \in i} p_\alpha$, and its codeword probabilities form a binary distribution over the two events $\{\mathrm{visit}, \mathrm{exit}\}$,

\begin{equation}
\label{eq:binary-dist}
    \mathcal{P}^{i}_{\mathrm{bin}}(\mathrm{visit}) = \frac{p^{\mathrm{vis}}_i}{p^{i}_{\circlearrowright}}, \qquad
    \mathcal{P}^{i}_{\mathrm{bin}}(\mathrm{exit}) = \frac{q_i}{p^{i}_{\circlearrowright}}.
\end{equation}
Since each module still has its own index codeword, movements between modules remain unambiguous.

A labeled partition is a partition $M$ together with a type $\tau_i \in \{\mathrm{resolved}, \mathrm{unresolved}\}$ for each of its modules $i$, which designates the module as either resolved or unresolved. We denote the sets of resolved and unresolved modules by $\mathrm{resolved} = \{i \mid \tau_i = \mathrm{resolved}\}$ and $\mathrm{unresolved} = \{i \mid \tau_i = \mathrm{unresolved}\}$, and, with slight abuse of notation, write $M$ also for the labeled partition. The index codebook does not depend on the types, so $q$ and $\mathcal{Q}$ are as in Section~\ref{sec:mapeq}. The lossy map equation of a labeled partition is
\begin{equation} \label{eq:lossy}
    L_{\mathrm{lossy}}(M)
    =
    q\,H(\mathcal{Q})
    \,+
    \sum_{i\in\mathrm{resolved}}
    p^{i}_{\circlearrowright}H(\mathcal{P}^{i})
    \,+
    \hspace{-1.4em}
    \sum_{i\in\mathrm{unresolved}}
    \hspace{-1.3em}
    p^{i}_{\circlearrowright}H(\mathcal{P}^{i}_{\mathrm{bin}}).
\end{equation}

\begin{figure*}[hpt!]
    \centering
    \includegraphics[width=\linewidth]{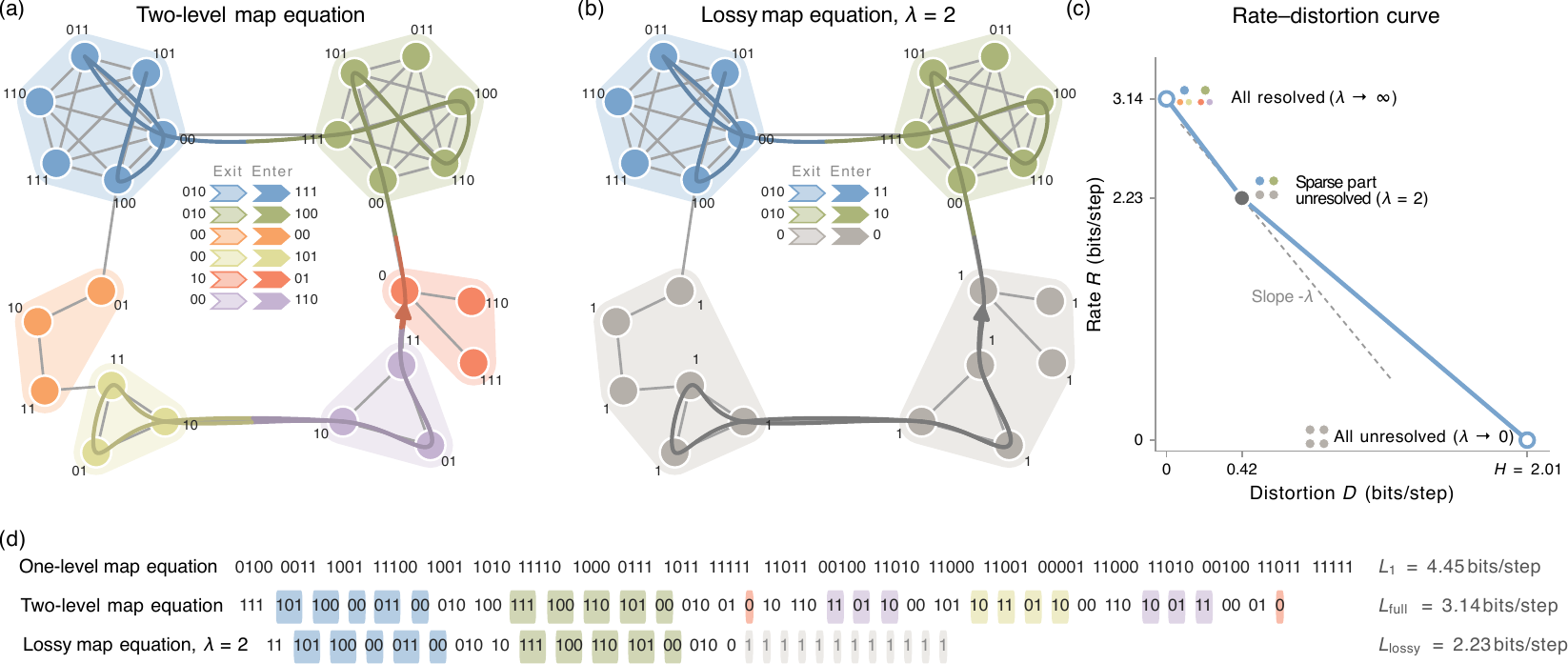}
    \caption{\textbf{Lossless and lossy descriptions of a random walk.}
    (a)~The two-level map equation splits the network into six modules and gives every node its own codeword within its module.
    (b)~The lossy map equation with $\lambda = 2$ turns four of the modules into one unresolved module (gray), whose nodes share the visit codeword 1. Exit and enter codewords are shown in the middle of each network, and the arrow traces a random walk, colored by the module the walker is in.
    (c)~Rate--distortion curve. Each vertex is a labeled partition with rate $R = L_\mathrm{lossy}$ and distortion $D = \sum_{i \in \mathrm{unresolved}} H_i$. The partition that minimizes the objective $J_\lambda = R + \lambda D$ is the lossless partition for $\lambda \ge 2.17$, the partition in (b) for $1.40 \le \lambda \le 2.17$, and the total collapse for $\lambda \le 1.40$. The dashed line has slope $-\lambda$ at $\lambda = 2$.
    (d)~The walk encoded with the one-level, two-level, and lossy map equations. Shaded codewords name nodes in the module of that color, and unshaded ones are index and exit codewords.}
    \label{fig:schematic}
\end{figure*}

Replacing a resolved module by an unresolved module reduces the description length because the identities of individual nodes are no longer encoded. If module $i$ were encoded losslessly, its contribution would be $L^{\mathrm{resolved}}_i = p^{i}_{\circlearrowright} H(\mathcal{P}^{i})$, and with the binary codebook it becomes $L^{\mathrm{bin}}_i = p^{i}_{\circlearrowright} H(\mathcal{P}^{i}_{\mathrm{bin}})$. Using Equations~\eqref{eq:module-dist} and \eqref{eq:binary-dist}, these are
\begin{align}
    L^{\mathrm{resolved}}_i &= -q_i \log_2 \frac{q_i}{p^{i}_{\circlearrowright}} - \sum_{\alpha \in i} p_\alpha \log_2 \frac{p_\alpha}{p^{i}_{\circlearrowright}}, \\
    L^{\mathrm{bin}}_i &= -q_i \log_2 \frac{q_i}{p^{i}_{\circlearrowright}} - p^{\mathrm{vis}}_i \log_2 \frac{p^{\mathrm{vis}}_i}{p^{i}_{\circlearrowright}}.
\end{align}
The exit terms are equal and cancel in the difference. Writing $p^{\mathrm{vis}}_i = \sum_{\alpha \in i} p_\alpha$ in the last term then gives the reduction in code length
\begin{align}
    \ell_i &= L^{\mathrm{resolved}}_i - L^{\mathrm{bin}}_i \nonumber \\
    &= -\sum_{\alpha \in i} p_\alpha \left( \log_2 \frac{p_\alpha}{p^{i}_{\circlearrowright}} - \log_2 \frac{p^{\mathrm{vis}}_i}{p^{i}_{\circlearrowright}} \right) \nonumber \\
    &= -\sum_{\alpha \in i} p_\alpha \log_2 \frac{p_\alpha}{p^{\mathrm{vis}}_i}, \label{eq:loss}
\end{align}
which measures the information lost about node identity within the module. Factoring out $p^{\mathrm{vis}}_i$ shows that $\ell_i$ equals $p^{\mathrm{vis}}_i$ times the entropy of the distribution $p_\alpha / p^{\mathrm{vis}}_i$, that is, times the conditional entropy of the node identity given that the walker is inside module $i$.

Comparing Equations~\eqref{eq:mapeq} and \eqref{eq:lossy} term by term, the index codebook and the resolved modules contribute equally to both, and each unresolved module contributes $L^{\mathrm{bin}}_i$ instead of $L^{\mathrm{resolved}}_i$. Therefore,
\begin{align}
    L_{\mathrm{lossy}}(M) &= L_{\mathrm{full}}(M)
    -
    \hspace{-1.4em}
    \sum_{i\in\mathrm{unresolved}}
    \hspace{-1.4em}
    \left( L^{\mathrm{resolved}}_i - L^{\mathrm{bin}}_i \right) \nonumber \\
    &= L_{\mathrm{full}}(M)
    -
    \hspace{-1.4em}
    \sum_{i\in\mathrm{unresolved}}
    \hspace{-1.4em}
    \ell_i. 
    \label{eq:identity}
\end{align}

An unresolved module can be viewed as a contraction of its nodes into a single self-looping super-node. The shared visit codeword then encodes that the walker stays within the super-node, and the exit codeword that it leaves. For a given labeled partition, $L_{\mathrm{lossy}}$ thus equals the map equation of a partially contracted network. Which parts of the network to contract, however, is not given in advance. Choosing them requires weighing the bits saved against the information lost, which we formulate next.

\subsection{A rate--distortion formulation}

Equation~\eqref{eq:identity} shows that leaving nodes unresolved always decreases the description length, with each unresolved module reducing the rate by exactly the amount of discarded node-identity information. Consequently, minimizing $L_{\mathrm{lossy}}$ alone leads to a degenerate solution, since assigning the entire network to a single unresolved module drives the rate to zero. A meaningful lossy description therefore requires balancing compression against the information that is lost.

This trade-off is the subject of rate--distortion theory, the theory of lossy compression~\cite{shannon1948mathematical,cover2006elements}. Here, what we compress is the sequence of steps of the random walk, not the network itself. Rate--distortion theory seeks a code that minimizes the rate, the average number of bits per step, subject to a constraint on the distortion, the information lost in the compression. Since $L_{\mathrm{lossy}}$ is the average number of bits per step of the lossy code, the rate is
\begin{equation}
    R = L_{\mathrm{lossy}}.
\end{equation}

A natural candidate for the distortion would be the discarded node identity. However, the purpose of the code is not just to identify nodes but to describe the trajectory of a moving random walker. A more relevant quantity is therefore the dynamical information carried by the walk. For node $\alpha$, the uncertainty in the next step is given by its local transition entropy
\begin{equation}
    h_\alpha = -\sum_\beta T_{\alpha\beta} \log_2 T_{\alpha\beta},
\end{equation}
with transition probabilities, $T_{\alpha\beta}$, defined in Section~\ref{sec:mapeq}. For a stationary Markov chain, the entropy rate, defined as the limit of the joint entropy of the first $t$ steps divided by $t$, equals the expected local transition entropy~\cite{cover2006elements}. For the random walk started from its stationary distribution, this gives the Markov entropy rate
\begin{equation}
    H = \lim_{t\to\infty} \frac{1}{t} H(X_1, \ldots, X_t) = \sum_\alpha p_\alpha h_\alpha,
\end{equation}
where $X_1, \ldots, X_t$ are the nodes visited in the first $t$ steps. It quantifies the intrinsic information generated by the random walk.

When a node is unresolved, the code no longer captures the dynamical information associated with visits to that node. The distortion introduced by an unresolved module is therefore the contribution of its nodes to the entropy rate. Summing over all unresolved modules gives
\begin{equation} \label{eq:distortion}
    D
    =
    \hspace{-1.4em}
    \sum_{i\in\mathrm{unresolved}}
    \hspace{-1.4em}
    H_i,
    \quad
    \text{where}
    \quad
    H_i
    =
    \sum_{\alpha\in i}
    p_\alpha h_\alpha,
\end{equation}
which measures the total dynamical information omitted by the lossy description. The distortion ranges from $D=0$, when all nodes are encoded individually, to $D=H$, when the entire network is unresolved.

Introducing a Lagrange multiplier, $\lambda$, to trade rate against distortion gives the objective
\begin{equation} \label{eq:objective}
    J_\lambda(M)
    =
    L_{\mathrm{lossy}}(M)
    +
    \lambda
    \hspace{-1.4em}
    \sum_{i\in\mathrm{unresolved}}
    \hspace{-1.4em}
    H_i,
\end{equation}
where $\lambda$ determines the cost, measured in transmitted bits, assigned to one bit of discarded dynamical information. 

Figure~\ref{fig:schematic} illustrates the idea on a small network with four communities. The standard map equation splits the two sparsely connected communities each into two modules and encodes every node visit, whereas the lossy map equation with $\lambda = 2$ turns both sparsely connected communities into a single unresolved module whose nodes share one visit codeword. The one-level code needs $L_1 = 4.45$ bits per step, the two-level code $L_{\mathrm{full}} = 3.14$, and the lossy code $L_{\mathrm{lossy}} = 2.23$. Figure~\ref{fig:schematic}(c) shows the corresponding trade-off. Encoding every node gives the lossless solution with $D = 0$ and $R = L_{\mathrm{full}}$, and leaving the entire network unresolved gives $D = H$ and $R = 0$. The solution with the two sparsely connected communities unresolved lies in between and minimizes $J_\lambda$ at $\lambda = 2$. Leaving them unresolved lowers the rate by 0.91 bits per step at a cost of 0.42 bits of distortion.

Substituting Equation~\eqref{eq:identity} into Equation~\eqref{eq:objective} gives
\begin{equation} \label{eq:objective-equiv}
    J_\lambda(M)
    =
    L_{\mathrm{full}}(M)
    -
    \hspace{-1.4em}
    \sum_{i\in\mathrm{unresolved}}
    \hspace{-1.4em}
    \bigl(
        \ell_i - \lambda H_i
    \bigr),
\end{equation}
revealing that each module contributes independently to the objective. It is only beneficial to leave a module unresolved if the reduction in description length exceeds the distortion penalty it incurs. For a fixed partition, the optimal type of each module is therefore given by
\begin{equation} \label{eq:type-rule}
    \text{module $i$ is unresolved}
    \iff
    \ell_i > \lambda H_i.
\end{equation}

That is, a module should be unresolved whenever the node-identity information it discards exceeds $\lambda$ times the dynamical information it contains. Modules whose nodes generate little transition uncertainty tend to satisfy this condition and are therefore compressed into unresolved modules, whereas modules that account for a large share of the entropy rate are preferentially retained as resolved modules. If the $n_i$ nodes of module $i$ have similar visit rates, Equation~\eqref{eq:loss} gives $\ell_i \approx p^{\mathrm{vis}}_i \log_2 n_i$, while $H_i = p^{\mathrm{vis}}_i \bar{h}_i$, with $\bar{h}_i$ the average transition entropy of its nodes. Thus $\ell_i/H_i \approx \log_2 n_i / \bar{h}_i$, and since $\bar{h}_i$ does not depend on $n_i$, larger modules with the same local connectivity remain unresolved up to larger $\lambda$.

\subsection{Optimizing the lossy map equation}
\label{sec:optimization}

Since Equation~\eqref{eq:type-rule} decides for each module whether it should be unresolved, we only need to search over partitions. Redefining $J_\lambda(M)$ as the objective with every module given its best type, Equations~\eqref{eq:objective-equiv} and \eqref{eq:type-rule} give
\begin{equation}
    J_\lambda(M) = L_{\mathrm{full}}(M) - \sum_i \max\bigl(0,\, \ell_i - \lambda H_i\bigr).
    \label{eq:J_max}
\end{equation}
We minimize Equation~\eqref{eq:J_max} with Infomap~\cite{mapequation2026software} (2.16.1), using $J_\lambda$ in place of the standard map equation. Infomap moves nodes to neighboring modules when this decreases the objective, aggregates the modules into single nodes, and repeats the procedure on the aggregated network until no further improvement is possible. We restrict the search to two-level partitions, as in Equation~\eqref{eq:mapeq}.

Rewriting Equation~\eqref{eq:loss} as
\begin{equation}
    \ell_i = p^{\mathrm{vis}}_i \log_2 p^{\mathrm{vis}}_i - \sum_{\alpha \in i} p_\alpha \log_2 p_\alpha
\end{equation}
shows that $\ell_i$ and $H_i$ depend only on sums over the nodes in module $i$. A node move therefore only changes the sums of the two modules involved, which are updated by adding or subtracting the node's terms. When a module is merged into a single node, the new node stores these sums. With the transition entropies $h_\alpha$ computed once before the search, the lossy map equation can be optimized as efficiently as the standard map equation.

\subsection{Selecting $\lambda$}
\label{sec:selecting_lambda}

Neither the rate nor the distortion of a labeled partition depends on $\lambda$. Hence, each candidate partition $M$ corresponds to a fixed point, $(D(M), R(M))$, in the rate--distortion plane. Partitions with the same objective $J$ lie on the line $R = J - \lambda D$ of slope $-\lambda$, so minimizing $J_\lambda$ amounts to sliding this line upward from below until it first touches an achievable point. As $\lambda$ varies, the minimizing partitions trace the lower convex hull of all achievable points~\cite{cover2006elements} (Figure~\ref{fig:schematic}(c)). We refer to this hull as the operational rate--distortion curve, since it is restricted to labeled partitions rather than arbitrary codes.

Ordering the hull vertices $M_0, \ldots, M_K$ by increasing distortion, from the lowest-distortion partition $M_0$ to the total collapse $M_K$, let $R_k$ and $D_k$ be the rate and distortion of $M_k$. Moving along the hull from $M_{k-1}$ to $M_k$ changes the objective by
\begin{equation}
    \begin{aligned}
        J_\lambda(M_k) - J_\lambda(M_{k-1}) &= (D_k - D_{k-1})\bigl(\lambda - \lambda_k^{+}\bigr), \\
        \text{where}\quad \lambda_k^{+} &= \frac{R_{k-1} - R_k}{D_k - D_{k-1}},
    \end{aligned}
    \label{eq:lambda_interval}
\end{equation}
so the objective decreases when $\lambda < \lambda_k^{+}$ and increases otherwise. Because the hull is convex, its slope $-\lambda_k^{+}$ becomes less steep with increasing $k$, so $\lambda_1^{+} \geq \lambda_2^{+} \geq \cdots \geq \lambda_K^{+}$. Along the hull, the objective therefore first decreases and then increases, and it is lowest at the vertex $M_k$ for which $\lambda_k^{-} \leq \lambda \leq \lambda_k^{+}$, with $\lambda_k^{-} = \lambda_{k+1}^{+}$. All other achievable points lie above the hull and therefore have a higher objective.

Because $\lambda$ has no single correct value, a useful partition should not depend on its exact choice. A partition that minimizes $J_\lambda$ over a wide range of $\lambda$ stays the same when $\lambda$ changes. A wide range also signals a clear gap in $\ell_i/H_i$ between the modules the partition leaves unresolved and those it resolves, as for the planted noise block in Section~\ref{sec:planted-noise}. We therefore propose to measure this robustness by the log-width
\begin{equation}
    \Delta_k = \ln \frac{\lambda_k^{+}}{\lambda_k^{-}},
    \label{eq:log_width}
\end{equation}
which compares the ends of the interval on a relative scale, since $\lambda$ is a ratio of bits.

In practice, we scan $\lambda$ over a uniform grid, given for each network. At each grid point, we run Infomap without initialization, keeping the best of 10 trials unless stated otherwise. We then make an upward and a downward warm-started pass over the grid, in which each run is initialized with the current best partition at the previous grid point and kept only if it lowers $J_\lambda$. This best-of scan lets good solutions propagate along the grid.

\begin{figure*}
    \centering
    \includegraphics[width=\linewidth]{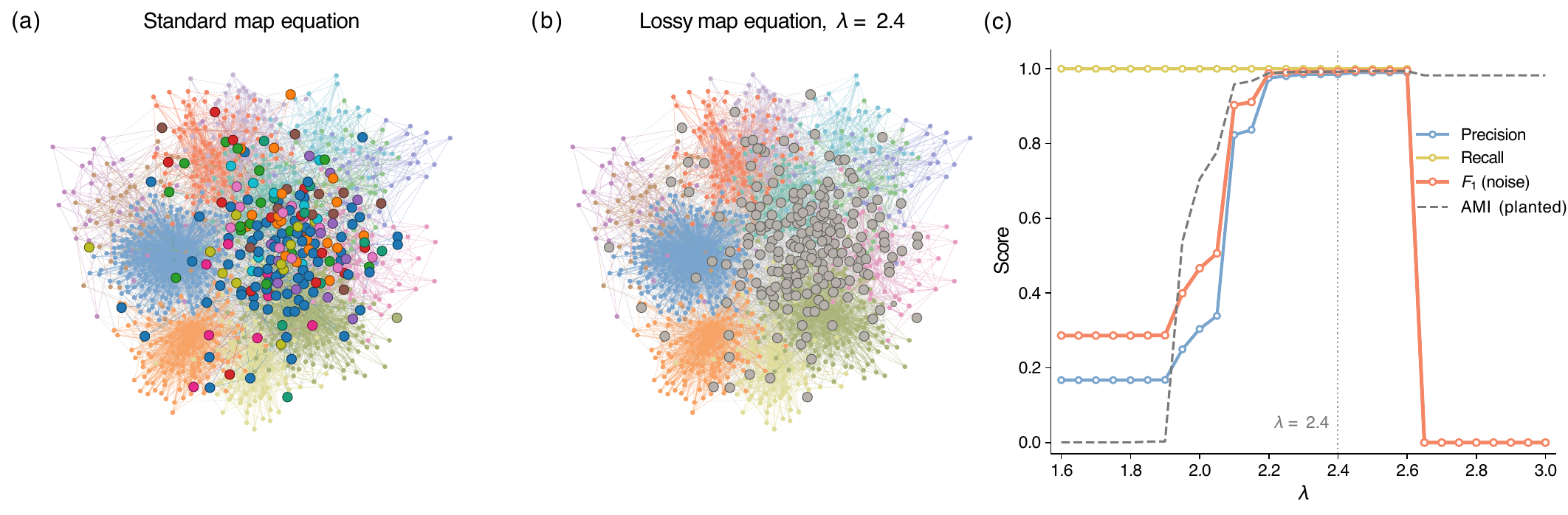}
    \caption{\textbf{Planted noise.} An LFR network with 1,000 nodes in thirteen communities, overlaid with a block of 200 noise nodes, which are drawn larger in (a) and (b). (a) The standard map equation recovers the thirteen communities but splits the noise block into eleven extra modules of 8 to 78 nodes. (b) The lossy map equation at $\lambda = 2.4$ resolves the thirteen communities and leaves the noise block unresolved (gray), together with three community nodes. (c) Noise detection versus $\lambda$. Precision, recall, and $F_1$ score the unresolved nodes against the noise block, and AMI compares the partition with the planted one, with the noise block as one module.}
    \label{fig:overlay}
\end{figure*}

The best partition at each grid point, with module types assigned by Equation~\eqref{eq:type-rule}, gives one point $(D, R)$. Together with the total-collapse point $(H, 0)$, these points define the lower convex hull. To keep solutions that differ in only a few nodes from splitting into several narrow intervals, we merge consecutive hull vertices whose sets of unresolved nodes have a Jaccard index of at least 0.9, and take the union of their $\lambda$-intervals. We select the merged group with the largest log-width, excluding the groups that contain $M_0$ or $M_K$, whose log-widths are unbounded. A nearly straight hull, or a selected group that leaves the large majority of the network unresolved, indicates that the network lacks a clear separation between structured regions and background nodes. 

The selection rule thus provides a default that requires no knowledge of the network, but the choice of $\lambda$ is ultimately up to the user. Because $\lambda$ is the number of transmitted bits one is willing to pay for one bit of dynamical information, it can be set to suit the application, for example to leave more of the network unresolved in noisy data. Alternatively, several levels of the hull can be reported, which is especially useful when no level dominates.

\section{Synthetic benchmarks}

We test the lossy map equation on networks with a planted noise block and on networks whose communities are observed incompletely. Details of the network generation are given in Appendix~\ref{app:benchmarks}. In both benchmarks, the background is a minority by construction, so we make the criterion of Section~\ref{sec:selecting_lambda} concrete. The selection rule finds no clear separation when the selected group leaves more than half of the nodes unresolved or has a log-width below 0.1, and the lossy map equation then returns the standard partition.

\subsection{Planted noise}
\label{sec:planted-noise}

\begin{table*}
    \caption{\textbf{Seven methods on ten realizations of the planted-noise benchmark of Figure~\ref{fig:overlay}.} Values are means over the ten networks, with the minimum and maximum in parentheses. Resolved modules (all): number of modules found. Resolved modules (with noise): number of modules containing some planted noise nodes. Largest resolved noise module: the resolved module with the most planted noise nodes, if it holds more noise than community nodes; (noise) its number of noise nodes and (comm.) its number of community nodes. Unresolved (noise): number of planted noise nodes that are unresolved. Unresolved (comm.): number of community nodes that are unresolved. OSLOM (homeless allowed): OSLOM leaves nodes that belong to no significant cluster homeless (in no cluster), counted as unresolved.}
    \label{tab:methods_LFR}
    \begin{tabular}{lcccccc}
        \toprule
         & \multicolumn{2}{c}{Resolved modules} & \multicolumn{2}{c}{Largest resolved noise module} & \multicolumn{2}{c}{Unresolved} \\
        \cmidrule(lr){2-3} \cmidrule(lr){4-5} \cmidrule(lr){6-7}
        Method & all & with noise & noise & comm. & noise & comm. \\
        \midrule
        Planted                  & \cA{13.0}{11--15} & --                & --                     & --             & 200 & 0 \\
        Standard map equation    & \cA{23.8}{17--27} & \cB{12.7}{6--19}   & \cC{\z62.0}{27--150}    & \cD{0.0}{}      & --                    & -- \\
        Regularized map equation & \cA{14.3}{12--17} & \cB{\z1.9}{1--3}   & \cC{197.9}{192--200}    & \cD{0.2}{0--1}  & --                    & -- \\
        Stochastic block model   & \cA{16.1}{14--19} & \cB{\z2.1}{1--4}   & \cC{198.7}{196--200}    & \cD{0.3}{0--2}  & --                    & -- \\
        Modularity               & \cA{14.0}{12--16} & \cB{\z6.2}{3--9}   & \cC{192.7}{188--197}    & \cD{0.0}{}      & --                    & -- \\
        OSLOM                    & \cA{13.7}{12--15} & \cB{\z8.5}{3--11}  & \cC{187.6}{178--197}    & \cD{6.5}{0--33} & --                    & -- \\
        OSLOM (homeless allowed) & \cA{13.7}{12--15} & \cB{\z1.2}{1--2}   & \cC{186.2}{177--193}    & \cD{6.4}{0--33} & \cE{\z13.6}{7--23}     & \cF{8.1}{0--46} \\
        Lossy map equation       & \cA{12.9}{10--15} & \cB{\z0.0}{}       & \cC{\z\z0.0}{}          & \cD{0.0}{}      & 200{}          & \cF{7.3}{0--47} \\
        \bottomrule
    \end{tabular}
\end{table*}

We use an LFR benchmark network~\cite{lancichinetti2008benchmark} with 1,000 nodes in thirteen communities and add a block of 200 noise nodes on top (Figure~\ref{fig:overlay}). The noise nodes are linked to each other at random, with a mean of five links within the block, and each sends two further links to randomly chosen community nodes. The block thus has no preferred community, and 28\% of the links of a noise node lead into the communities. We scan $\lambda$ from 1.60 to 3.40 in steps of 0.05.

The standard map equation finds the thirteen communities and eleven additional modules made up only of noise nodes, and places one noise node in a community (Figure~\ref{fig:overlay}(a)). It thus encodes the noise as if it were community structure. The lossy map equation with $\lambda = 2.4$ instead leaves the block unresolved as one module (Figure~\ref{fig:overlay}(b)). The module contains all 200 noise nodes and three low-degree community nodes, which are cheaper to leave unresolved than to resolve. The community nodes are otherwise partitioned as planted, with an AMI of 0.994, close to the 0.998 of the standard map equation. The small difference comes from the three unresolved community nodes.

The ratio $\ell_i/H_i$ explains this result. It measures how many bits a module saves per bit of dynamical information lost when it is unresolved, and by Equation~\eqref{eq:type-rule}, a module becomes an unresolved module when the ratio exceeds $\lambda$. For the planted partition, the noise block has $\ell_i/H_i = 2.62$ and every community at most 1.83, so any $\lambda$ in between leaves the block unresolved and resolves all the communities. The optimized partitions follow this prediction, with near-perfect noise detection for $\lambda \in [2.20, 2.60]$ (Figure~\ref{fig:overlay}(c)). Below $\lambda \approx 2.15$, the lossy map equation leaves communities unresolved together with the noise. Above $\lambda \approx 2.61$, it resolves the block again and splits it into noise-only modules, as the standard map equation does, while the communities stay intact. The selection rule of Section~\ref{sec:selecting_lambda} picks $\lambda \in [2.18, 2.61]$ without using the planted partition, which includes $\lambda = 2.4$.

We compare the lossy map equation to six other methods on ten realizations of the benchmark
(Table~\ref{tab:methods_LFR}, details in Appendix~\ref{app:benchmarks}). The methods are the standard map equation, the regularized map equation~\cite{smiljanic2021mapping} with its default regularization strength of 1, a degree-corrected stochastic block model~\cite{karrer2011stochastic, peixoto_graph-tool_2014}, modularity
maximization~\cite{traag2019louvain}, and OSLOM~\cite{lancichinetti2011finding}, which can leave nodes that belong to no statistically significant cluster unassigned. The regularized map equation combines the observed links with a Bayesian prior that smooths the flow in sparse networks, so that modules resting on few links are less likely to be detected. The regularized map equation, the stochastic block model and modularity avoid the fragmentation of the standard map equation, but collect the planted noise block into a single module of 188--200 of the 200 noise nodes and report it alongside the planted communities. The regularized map equation does so for every regularization strength from 0.25 to 1.5, and from a strength of 2 it merges nine of the ten networks into a single module (Appendix~\ref{app:benchmarks}). The stochastic block model also finds more modules than there are planted communities, 16.1 against 13 on average, because it splits groups of high-degree nodes off from their communities. Modularity leaves the remaining noise nodes scattered over the communities, so that 6.2 modules contain noise on average. OSLOM does not separate the noise either. It reports the planted noise block as a cluster of 187.6 noise nodes and 6.5 community nodes on average, and spreads the remaining noise nodes over other clusters, so that 8.5 clusters contain noise. When OSLOM may leave nodes homeless, it leaves out only 13.6 of the 200 noise nodes on average, together with 8.1 community nodes. These methods are not wrong by their own criteria. The noise block has more internal links than a random network with the same degrees, so a method that looks for such groups finds it. The lossy map equation instead asks whether naming the block pays for itself, and for the noise block it does not. It leaves all 200 noise nodes unresolved in every network, and in nine of the ten networks at most six community nodes. In the tenth, it also leaves 47 community nodes unresolved.

\begin{figure*}[hpt!]
    \centering
    \includegraphics[width=\linewidth]{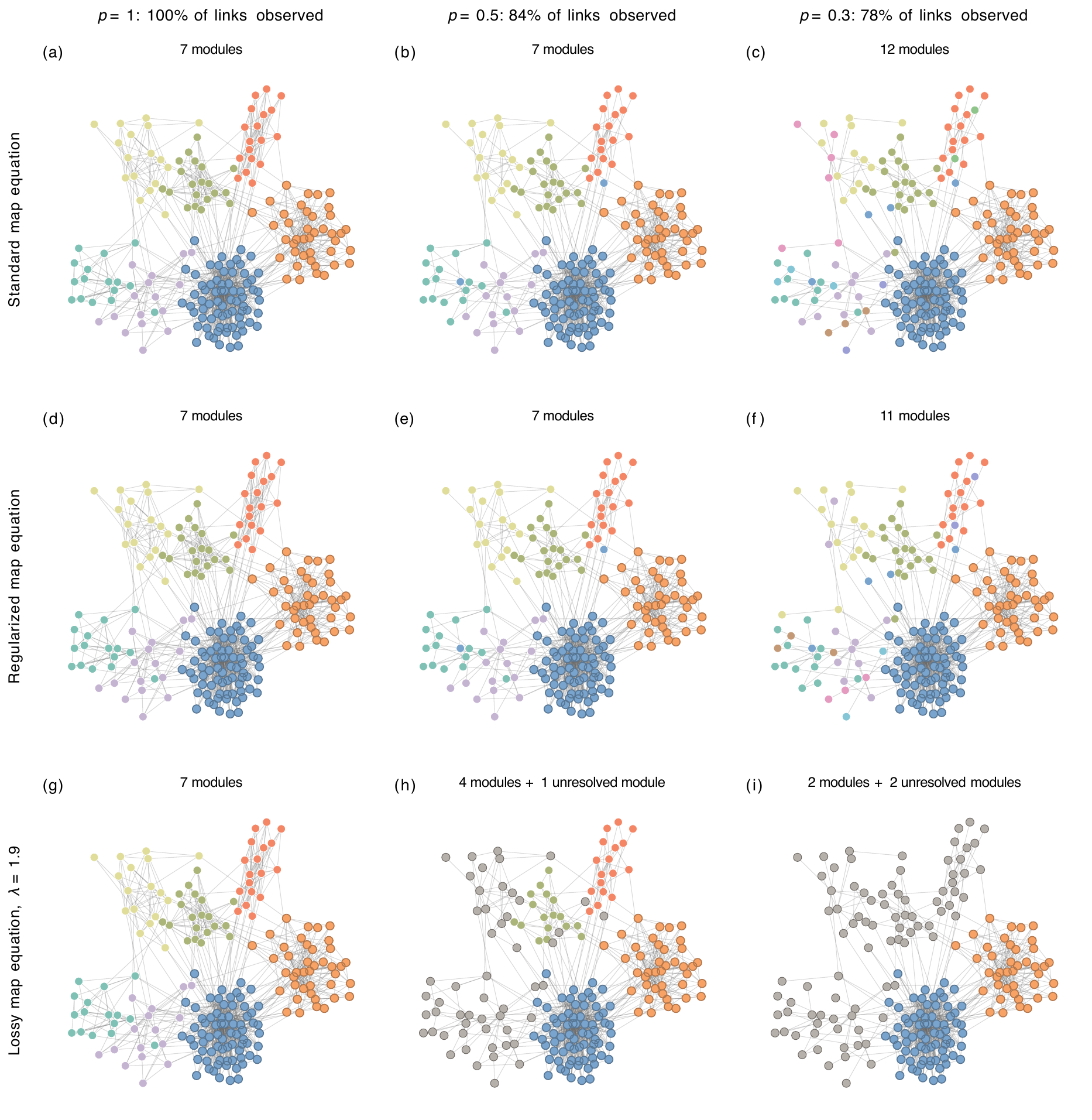}
    \caption{\textbf{Incompletely observed communities in an LFR network.} All links of the two protected communities are observed, and the other five are observed incompletely. The columns show $p = 1$, $0.5$, and $0.3$ (100\,\%, 84\,\% and 78\,\% of all links observed), and the rows show the standard map equation (a--c), the regularized map
    equation (d--f), and the lossy map equation at $\lambda = 1.90$ (g--i). The protected communities are marked by a darker ring and keep their colors in every panel. Gray nodes are unresolved.}
    \label{fig:protect_visual}
\end{figure*}

\begin{table*}
    \caption{\textbf{Seven methods on ten realizations of the incompletely observed benchmark of Figure~\ref{fig:protect_visual}.} Values are means over the ten networks, with the minimum and maximum in parentheses. AMI prot.\ and AMI incompl.: AMI between the partition and the planted communities, on the protected and on the incompletely observed nodes the method clusters, in networks where it clusters at least ten of them. Clustered: percentage of the incompletely observed nodes that the method places in resolved modules. OSLOM (homeless allowed) leaves homeless nodes unclustered, and the lossy map equation unresolved nodes.}
    \label{tab:methods_protected}
    \begin{tabular}{lcccccc}
        \toprule
         & \multicolumn{3}{c}{$p = 0.5$} & \multicolumn{3}{c}{$p = 0.3$} \\
        \cmidrule(lr){2-4} \cmidrule(lr){5-7}
        Method & AMI prot. & AMI incompl. & Clustered (\%) & AMI prot. & AMI incompl. & Clustered (\%) \\
        \midrule
        Standard map equation    & \pA{0.99}{0.97--1.00} & \pB{0.86}{0.67--0.95} & \pC{100}{}       & \pD{0.99}{0.97--1.00} & \pE{0.59}{0.45--0.74}    & \pF{100}{} \\
        Regularized map equation & \pA{0.99}{0.93--1.00} & \pB{0.93}{0.77--1.00} & \pC{100}{}       & \pD{0.80}{0.00--1.00} & \pE{0.53}{0.00--0.82}    & \pF{100}{} \\
        Stochastic block model   & \pA{0.89}{0.78--1.00} & \pB{0.83}{0.69--1.00} & \pC{100}{}       & \pD{0.89}{0.79--1.00} & \pE{0.30}{$-$0.03--0.63} & \pF{100}{} \\
        Modularity               & \pA{0.91}{0.55--1.00} & \pB{0.94}{0.85--1.00} & \pC{100}{}       & \pD{0.90}{0.54--1.00} & \pE{0.75}{0.58--0.89}    & \pF{100}{} \\
        OSLOM                    & \pA{0.99}{0.96--1.00} & \pB{0.90}{0.76--1.00} & \pC{100}{}       & \pD{1.00}{0.97--1.00} & \pE{0.55}{0.17--0.89}    & \pF{100}{} \\
        OSLOM (homeless allowed) & \pA{1.00}{0.97--1.00} & \pB{0.95}{0.76--1.00} & \pC{\z88}{83--94} & \pD{1.00}{0.97--1.00} & \pE{0.65}{0.00--1.00}    & \pF{\z76}{61--93} \\
        Lossy map equation       & \pA{0.99}{0.97--1.00} & \pB{0.92}{0.78--1.00} & \pC{\z26}{0--100} & \pD{0.99}{0.97--1.00} & \pE{1.00}{}              & \pF{\z\z3}{0--19} \\
        \bottomrule
    \end{tabular}
\end{table*}

\subsection{Incomplete observations}
\label{sec:degrading}
\subsubsection*{An example network}

Here we ask whether the lossy map equation responds to which parts of the network are incompletely observed, rather than to how sparse the network is overall. Real networks are rarely observed evenly, and some regions are measured thoroughly while many links go unobserved in others. We use a smaller LFR network with 200 nodes in seven communities. We observe all links of the two largest communities (72 and 41 nodes), which we call protected, and observe the other five (87 nodes) only incompletely, which we call incomplete. Each link within the incomplete part is observed with probability $p$, and each link between the two parts with probability $(1+p)/2$. At $p = 0.5$ and $0.3$, 84\,\% and 78\,\% of all links are observed. 
We scan $\lambda$ from 1.20 to 5.00 in steps of 0.02. 

The standard and regularized map equations fragment the incomplete communities once most of their links are unobserved, into twelve and eleven modules at $p = 0.3$, and report every fragment as a module (Figure~\ref{fig:protect_visual}(a--f)). Other regularization strengths do not change this picture (Appendix~\ref{app:benchmarks}). For the lossy map equation, the selection rule picks the partition with all five incomplete communities unresolved at $p = 0.3$, for $\lambda \in [1.62, 2.25]$, and the partition with the three communities with the fewest observed links unresolved at $p = 0.5$, for $\lambda \in [1.77, 2.04]$. Any $\lambda$ in the overlap $[1.77, 2.04]$ gives both selected partitions, so we show all panels of Figure~\ref{fig:protect_visual} at its geometric midpoint, $\lambda = 1.90$, which lies furthest from both ends. With all links observed, the rule finds no clear separation, and the lossy map equation resolves all seven communities. With links unobserved, it leaves the incomplete communities unresolved, and all
three methods recover the protected communities exactly (Figure~\ref{fig:protect_visual}(g--i)).
As for the planted noise, the ratio $\ell_i/H_i$ explains this result. Unobserved links lower the entropy of the incomplete communities faster than their naming cost, so for the planted partition their $\ell_i/H_i$ rise from 1.19--1.39 with all links observed to 2.00--2.28 at $p = 0.3$, while the protected communities stay at 1.35 and 1.51 (Appendix~\ref{app:degraded}).

We compare the seven methods of Table~\ref{tab:methods_LFR} on ten realizations of this benchmark (Table~\ref{tab:methods_protected}, Appendix~\ref{app:benchmarks}). On the protected communities, all methods agree closely with the planted partition (mean AMI 0.89--1.00), except the regularized map equation at $p = 0.3$, which merges two of the ten networks into a single module. On the incompletely observed communities, the methods that cluster every node do well at $p = 0.5$ (AMI 0.83--0.94) but fall to 0.30--0.75 at $p = 0.3$, where they report fragments of these communities as modules. OSLOM with homeless nodes allowed clusters 88\,\% and 76\,\% of the incompletely observed nodes, with AMI 0.95 and 0.65. The lossy map equation instead leaves almost all of them unresolved. Where the selection rule finds a clear separation, it clusters 8\,\% of them at $p = 0.5$ and 3\,\% at $p = 0.3$, and in the three networks where it resolves at least ten, they are grouped exactly as planted (AMI 1.00). At $p = 0.5$, the rule finds no clear separation in two networks, where the lossy map equation returns the standard partition, which raises its mean to 26\,\%, and its AMI to 0.92. The lossy map equation thus resolves fewer of the incompletely observed nodes than OSLOM, but only those it can place correctly.

\subsubsection*{All communities observed incompletely}
\begin{figure}[hpt!]
    \centering
    \includegraphics[width=\linewidth]{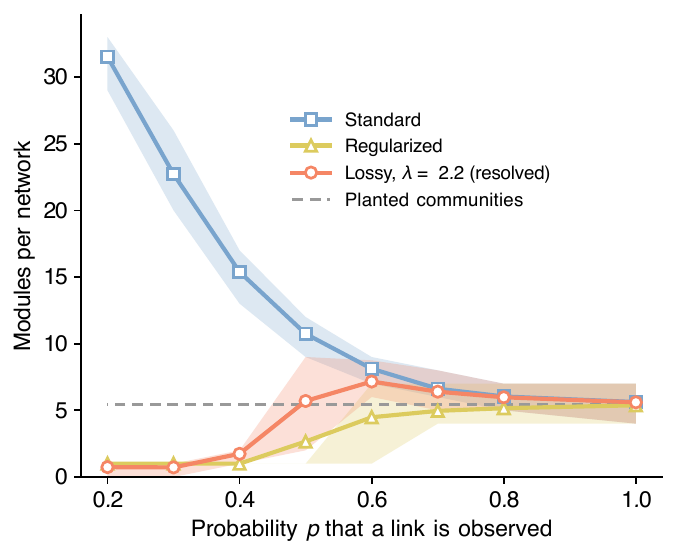}
    \caption{\textbf{All communities observed incompletely.} Modules per network against the probability $p$ that a link is observed, for the standard and regularized map equations, and resolved modules for the lossy map equation ($\lambda = 2.2$). Lines show means over 50 networks from the generator of Figure~\ref{fig:protect_visual}, including the network shown there. Bands show the 25th--75th percentile range across networks. The networks have two to nine planted communities (dashed line: the mean, 5.4).}
    \label{fig:degrade_all}
\end{figure}

Figure~\ref{fig:degrade_all} shows the same experiment without protected communities, so that every community is observed incompletely. It covers 50 networks from the same generator, including the network of Figure~\ref{fig:protect_visual} and 49 others with two to nine planted communities each. The standard map equation splits the incompletely observed communities into ever more fragments, 31 modules on average at $p = 0.2$. The regularized map equation merges the whole network into a single module at $p = 0.4$ and below. The lossy map equation resolves about as many modules as there are planted communities down to $p = 0.5$, keeping those with the lowest $\ell_i/H_i$, and leaves almost everything unresolved below that.

\subsubsection*{Larger networks}

To see whether this behavior holds in larger networks, we observe communities incompletely in the same way as in the first example, in ten LFR-style networks with 10{,}000 nodes and on average 105 communities (Appendix~\ref{app:benchmarks}). We protect communities in random order until they cover 60\,\% of the nodes, which leaves on average 63 communities protected and 42 observed incompletely. For the lossy map equation, we choose $\lambda$ with the selection rule in each network.

With at least 70\,\% of the links within the incomplete communities observed, the selection rule finds no clear separation, and all three methods recover the planted communities. As fewer links are observed, the standard and regularized map equations split the incomplete communities into ever more fragments and report each of them as a module. The lossy map equation instead resolves about as many modules as there are protected communities and leaves 97--98\,\% of the incomplete communities unresolved. It finds a clear separation in three of the ten networks at $p = 0.6$ and in nine or all ten below. When the fewest links are observed, pieces of the incomplete communities stay resolved, but the lossy map equation still resolves five to six times fewer modules than the other two methods.

\subsection{Replication}
\label{sec:replication}

\begin{figure}[t]
  \centering
  \includegraphics[width=\columnwidth]{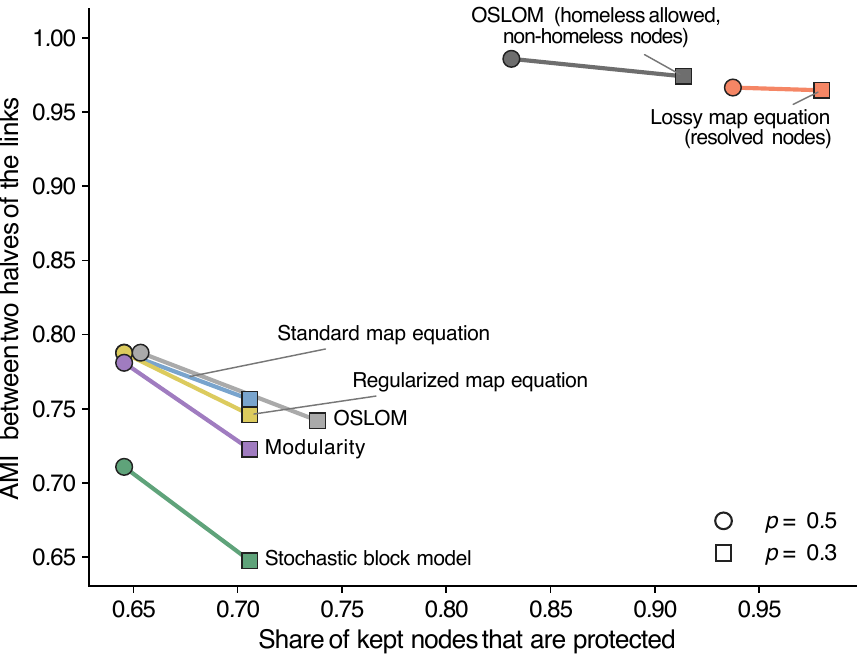}
    \caption{\textbf{Replication across random halves of the observed links.} AMI between the partitions of two random halves of the observed links, on the nodes each method keeps in both halves, against the share of those nodes that are protected, in the larger networks with communities protected in random order, at $p = 0.5$ (circles) and $p = 0.3$ (squares). Points are means over ten networks.}
    \label{fig:replication_large}
\end{figure}

Fewer resolved modules help only if the modules that remain are reliable. We test this in the larger networks by splitting the observed links of each network at random into two halves, running each method on each half, and measuring how well the two partitions agree by AMI (Figure~\ref{fig:replication_large}). We do this at $p = 0.5$ and $0.3$, where 80\,\% and 73\,\% of all links are observed, and compare the lossy map equation with the standard and regularized map equations and the four methods of Table~\ref{tab:methods_LFR}. Each method is compared on the nodes it keeps in both halves. Methods that assign every node to a module keep all nodes, OSLOM with homeless nodes allowed keeps the nodes that are homeless in neither half, and the lossy map equation keeps the nodes it resolves in both halves. For the lossy map equation, we average only over the networks where the selection rule finds a clear separation in both halves, seven at $p = 0.5$ and nine at $p = 0.3$. Because the protected communities cover 60\,\% of the nodes, about two thirds of the nodes present in both halves are protected, and a method that keeps every node sits at that share.

The methods that assign every node to a module agree at AMI 0.71--0.79 at $p = 0.5$ and 0.65--0.76 at $p = 0.3$. Their partitions of the protected communities replicate, but those of the incompletely observed communities do not (AMI 0.07--0.65 on those nodes). The lossy map equation resolves about 5{,}300 of the 8{,}400--9{,}200 nodes present in both halves, 94\,\% and 98\,\% of them protected, and its partitions of the two halves agree at AMI 0.97. OSLOM with homeless nodes allowed replicates as well (0.99 and 0.97) but keeps more incompletely observed nodes, 17\,\% and 9\,\% of those it keeps against 6\,\% and 2\,\% for the lossy map equation. Both leave 15--18\,\% of the protected nodes out in at least one half, because halving the links also thins the protected communities.

\section{Protein interaction networks}
\label{sec:ppi}

\begin{figure*}
  \centering
  \includegraphics[width=\textwidth]{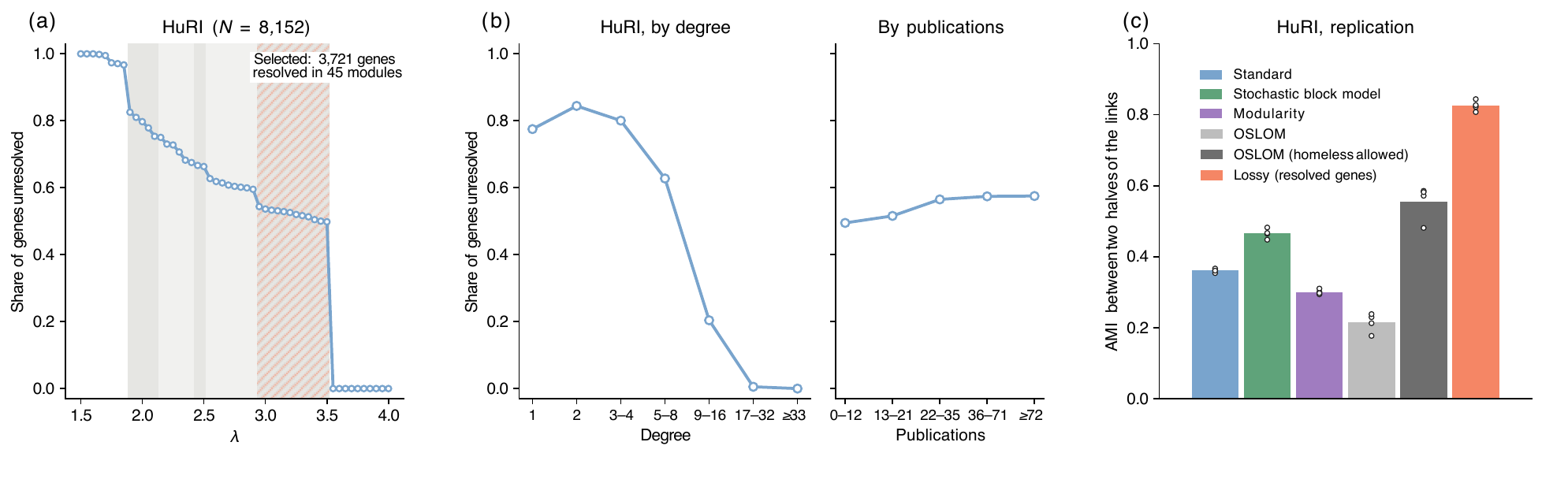}
    \caption{\textbf{The lossy map equation on human protein interaction networks.} (a) Share of genes unresolved versus $\lambda$ in HuRI. The hatched band marks the selected group. (b) Share of HuRI genes unresolved at the selected group, by degree (left) and by the number of publications about each gene, in bins that each hold a fifth of the genes (right). (c) Replication of the modules in HuRI. We split the links at random into two halves, run each method on each half, and measure by AMI how well the two partitions agree on the genes the method keeps in both halves: all genes for the methods that assign every gene to a module, the genes that are homeless in neither half for OSLOM with homeless nodes allowed, and the genes resolved in both halves for the lossy map equation. The regularized map equation puts every half into a single module and is not shown. Bars are means over four splits, and dots show single splits.}
  \label{fig:ppi}
\end{figure*}

Protein interaction networks are sparse, and many genes have only one or two observed interactions.
With so few links, it is unclear which module such a gene belongs to. However, community detection methods must still place it in one. We use four human networks from the HuRI project~\cite{luck2020}, described in Table~\ref{tab:ppi} and Appendix~\ref{app:ppi}. HuRI comes from systematic yeast two-hybrid screens that test all proteins in the same way. Lit-BM and Lit-all collect interactions reported in published small-scale experiments. Lit-BM keeps only direct interactions reported at least twice, whereas Lit-all keeps every reported pair. Both are biased towards well-studied proteins, which have more recorded partners. The fourth network is the union of HuRI and Lit-BM. We ask whether the lossy map equation leaves genes unresolved because they are sparsely connected or because they are less studied, and whether the part of the network it resolves is more reliable.

In HuRI, the lossy map equation resolves 3,721 of the 8,152 genes, in 45 modules (Figure~\ref{fig:ppi}(a)). The selected group is the widest of five and leaves 54\,\% of the genes unresolved. The other three networks show no clear separation (Section~\ref{sec:selecting_lambda}): in Lit-BM, the selected group leaves 82\,\% of the genes unresolved, and in Lit-all and the union, the hull is a graded ladder of narrow groups of similar width (Appendix~\ref{app:ppi}). In HuRI, whether a gene is unresolved depends on its degree but not on how often it has been studied (Figure~\ref{fig:ppi}(b)). Of the genes with one link, 78\% are unresolved, and none of those with
more than 32 links, while the share unresolved varies only between 49\% and 58\% across fifths of the publication counts. In the literature networks, less-studied genes are unresolved more often, but mainly because they have fewer recorded links (Appendix~\ref{app:ppi}). Rather than building new modules, the lossy map equation keeps the larger and denser modules of the standard map equation and dissolves the rest.

To test whether the resolved part is more reliable, we ask whether its modules can be found again from different data. As for the larger synthetic networks (Section~\ref{sec:replication}), we split the links of each network at random into two halves, run each method on each half, including the selection of $\lambda$ for the lossy map equation, and measure how well the two partitions agree by AMI on the genes the method keeps in both halves (Figure~\ref{fig:ppi}(c)). A module supported by many links appears in both halves, whereas a module that rests on a few links does not.

In HuRI, the lossy partitions of the two halves agree at AMI 0.83 on the genes they resolve. The methods that assign every gene to a module agree at only 0.21--0.47, and OSLOM with homeless nodes allowed at 0.56 on the genes it keeps. The regularized map equation puts every half into a single module (Appendix~\ref{app:ppi}). On the genes the lossy map equation resolves, the standard partitions agree at 0.75, so the lossy map equation also groups them more consistently, and an equally large set of high-degree genes replicates at only 0.61, so it does more than drop sparsely connected genes. If we instead take, in both halves, the level that resolves the same share of the genes, from 20\% to 40\%, the lossy map equation still replicates better than the standard partitions of the same genes in HuRI and the union
(Appendix~\ref{app:ppi}).

In the literature networks, the lossy map equation helps less, and its partitions replicate less
well than the standard partitions of the same genes. In Lit-all, the two halves select very
different levels, and Lit-BM, with a median degree of two, is too sparse to split, so the two halves
resolve largely different genes.

Replication within a network does not show that the resolved modules are correct. The union combines
the systematic screen of HuRI, with about thirteen links per gene, and the curated literature links of
Lit-BM, with about 4.5 links per gene, each supported by at least two pieces of evidence. Of the links inside resolved modules, 97\% come from the screen, whereas half of the links among unresolved
genes are literature links. The lossy map equation resolves the densely observed part of a network,
which need not be its best-supported part.

\section{Conclusion}

We have shown that lossy compression of network flows retains essential community structure in imperfect network data and leaves the rest unresolved. The lossy map equation relaxes the standard map equation's requirement that every node be resolved in its module, and balances the bits saved by leaving a module unresolved against the information about the flow that is lost.

In synthetic networks, the lossy map equation separated a planted noise block from the communities and left unresolved the incompletely observed communities that several standard community detection methods fragmented into many small modules. In the protein interaction networks, it left genes unresolved because they had few links, not because they had been little studied. In HuRI, the resolved modules replicated better across random halves of the links than the modules of the other methods. The resolved modules cover the parts of a network with many observed links, which need not be the parts whose links have the most evidence.

With imperfect data, asking how much of a network is worth describing matters as much as asking how to describe it. The lossy map equation answers both questions with one description and lets the data decide how much of the network to resolve.

\section{Acknowledgments}
We thank Anton Holmgren for help implementing the lossy map equation in Infomap and for valuable feedback. M.L.\ was supported by the Wallenberg AI, Autonomous Systems and Software Program (WASP)\cite{wasp}, funded by the Knut and Alice Wallenberg Foundation. 
M.R.\ was supported by the Swedish Research Council (no.~2023-03705).

\bibliographystyle{unsrt}

%\onecolumngrid
\appendix
\renewcommand{\thefigure}{A\arabic{figure}}
\renewcommand{\thetable}{A\Roman{table}}
\setcounter{figure}{0}
\setcounter{table}{0}

\newpage
\appendix

\section{Benchmark Networks}
\label{app:benchmarks}

\textit{Planted noise.} The community structure comes from an LFR benchmark graph generated with NetworkX 3.6~\cite{hagberg2008exploring} ($N = 1000$, degree exponent $\tau_1 = 2.5$, community-size exponent $\tau_2 = 1.5$, average degree $\langle k \rangle = 12$, mixing parameter $\mu = 0.1$, minimum community size 30, and seed 3). The realized graph has 5,967 links, degrees between 3 and 221, and 13 communities of 32--214 nodes, with a realized mixing of 0.15. Pairs of the $N_\mathrm{noise} = 200$ noise nodes are linked independently with probability $p_\mathrm{link} = 5/(N_\mathrm{noise} - 1)$, and every noise node is guaranteed at least one neighbor inside the block. Each noise node also sends two links to LFR nodes chosen uniformly at random. A noise node thus sends on average 2 of its 7 links into the communities ($\mu_\mathrm{noise} = 2/7$ by design and 28\% in the realized graph). The combined network has 1,200 nodes and 6,872 links. The three community nodes in the unresolved module of Figure~\ref{fig:overlay}(b) have degrees 5, 6, and 5, with one, two, and no links into the block.

\textit{Method comparison.} The ten realizations in Table~\ref{tab:methods_LFR} are generated in the
same way as the network of Figure~\ref{fig:overlay}, each with a new LFR seed and a new noise block. They have 11--15 communities. We run the standard map equation (two-level Infomap, 10 trials) and the regularized map equation with regularization strength 1 (10 trials). We fit a degree-corrected stochastic block model by minimizing its description length with graph-tool~\cite{karrer2011stochastic, peixoto_graph-tool_2014}, keeping the best of 10 runs, and maximize modularity with the Leiden
algorithm~\cite{traag2019louvain} (resolution 1, best of 50 runs). We run OSLOM~\cite{lancichinetti2011finding} (v2.5)
with default settings and report its finest hierarchical level. By default, OSLOM assigns every
node with a clustered neighbor to a cluster; with its singlet option, it leaves nodes that belong
to no significant cluster homeless, and we count those as unresolved. For the lossy map equation,
we scan $\lambda$ as for Figure~\ref{fig:overlay}, but keep the best of 30 trials per grid point:
with 10, the search sometimes left a community merged into the unresolved module, although the planted partition had a lower $J_\lambda$. On each network we use the $\lambda$ chosen by the selection
rule of Section~\ref{sec:selecting_lambda} ($\lambda = 2.20$--$2.40$).

\textit{Regularization strength.} We ran the regularized map equation with strengths 0.1, 0.25, 0.5, 0.75, 1, 1.25, 1.5, 2, 3, and 5 on the ten planted-noise networks of Table~\ref{tab:methods_LFR} and on the ten incompletely observed networks of Table~\ref{tab:methods_protected} at $p = 1$, 0.5, and 0.3. On the planted-noise networks, strengths from 0.25 to 1.5 collect 186--200 of the 200 noise nodes into one module, as the default does; strength 0.1 splits the block into fragments, as the standard map equation does; and strengths of 2 and above merge nine or all ten networks into a single module. On the incompletely observed networks, a network either keeps its fragmented partition or collapses into one module. With all links observed, the first collapse occurs at strength 1.5, and nine networks collapse at 2; at $p = 0.5$, two collapse at 1.25 and nine at 1.5; at $p = 0.3$, two collapse already at the default strength, six at 1.25, and all ten at 1.5.

\textit{Incomplete observations example network.} This network is generated in the same way ($N = 200$, $\tau_1 = 2.5$, $\tau_2 = 1.5$, $\langle k \rangle = 10$, $\mu = 0.08$, minimum community size 15, and seed 15) and has 1,062 links and seven communities, with a realized mixing of 0.09. To simulate incomplete observations, we visit every link once, in random order, and keep it with a probability that depends on its endpoints. Links with both endpoints in protected communities, within one or between the two, are always observed. Links with both endpoints in incomplete communities are observed with probability $p$, and links between a protected and an incomplete community with probability $(1+p)/2$. No node loses all its links. At $p = 0.5$ and $p = 0.3$, 52\,\% and 33\,\% of the links within the incomplete communities are observed, and 84\,\% and 78\,\% of all links. Because the search is stochastic, we run the standard and regularized map equations with 20 random seeds of 20 trials each and keep the partition with the shortest description length.

\textit{Method comparison on incompletely observed networks.} The ten realizations in Table~\ref{tab:methods_protected} are generated as the network of Figure~\ref{fig:protect_visual}, each with a new LFR seed, and the first is the network of Figure~\ref{fig:protect_visual}. They have four to seven communities, 5.4 on average. We protect the two largest communities, and further ones, largest first, until the protected communities cover more than half of the nodes, so that the incompletely observed part is a minority. This leaves 2.2 communities with 131.6 nodes protected on average, and 68.4 nodes (41--87) observed incompletely. We run the standard and regularized map equations with 20 random seeds of 20 trials each and keep the partition with the shortest description length, and the stochastic block model, modularity, and OSLOM as for Table~\ref{tab:methods_LFR}. For the lossy map equation, we scan $\lambda$ from 1.20 to 5.00 in steps of 0.02 and use the $\lambda$ the selection rule picks in each network ($\lambda = 1.64$--$2.16$). At $p = 0.5$, the rule finds no clear separation in two networks, and the lossy map equation returns the standard partition there.

\textit{Larger networks.} The larger networks follow the recipe of the LFR benchmark~\cite{lancichinetti2008benchmark}. Degrees follow a power law with exponent 2.5 and mean about 12, community sizes follow a power law with exponent 1.5 between 30 and 300 nodes, and the target mixing is $\mu = 0.1$ (realized 0.13). Links are drawn with a configuration model within and between communities. Unlike the original algorithm, we discard self-loops, multiple links, and external links that fall inside a community instead of rewiring them, so degrees and mixing hold on average rather than exactly. We use $N = 10{,}000$ and ten networks for each value of $p$. Communities are protected in random order until they cover 60\,\% of the nodes, which leaves on average 63 of the 105 communities protected. Links are then observed as in the example network: links within the protected part always, links within the incomplete communities with probability $p$, and links between the two parts with probability $(1 + p)/2$. Because no node loses all its links, 14\,\% of the links within the incomplete communities remain observed at $p = 0.1$.

We run the standard and regularized map equations with 10 trials. For the lossy map equation, we scan $\lambda$ from 1.20 to 6.00 in steps of 0.05, since the collapse threshold grows with the network size, and choose $\lambda$ with the selection rule of Section~\ref{sec:selecting_lambda} in each network. Where the rule finds no clear separation, the lossy map equation returns the standard partition. This happens in all networks for $p \geq 0.8$, in seven of the ten at $p = 0.6$, and in one at $p = 0.5$. For the standard and regularized map equations, we average the number of modules over all ten networks, and for the lossy map equation over the networks where the rule finds a clear separation.

\textit{Replication in larger networks.} For Figure~\ref{fig:replication_large}, we use the ten networks at $p = 0.5$ and $p = 0.3$. Each observed link goes to one of two halves with probability $1/2$, and a node belongs to a half if it has at least one link there. We compare the two halves on the nodes present in both, about 9{,}200 at $p = 0.5$ and 8{,}400 at $p = 0.3$. On each half, we run the standard and regularized map equations with 10 trials, and the stochastic block model, modularity, and OSLOM with and without homeless nodes as for Table~\ref{tab:methods_LFR}. For the lossy map equation, we scan $\lambda$ from 1.2 to 6.0 in steps of 0.1 with the best of 5 trials per grid point and the warm-started passes, and apply the selection rule of Section~\ref{sec:selecting_lambda}. The rule finds no clear separation in at least one half of three networks at $p = 0.5$ and one at $p = 0.3$, and these networks do not enter the mean for the lossy map equation. Each method is compared on the nodes it keeps in both halves: all nodes for the methods that assign every node to a module, the nodes that are homeless in neither half for OSLOM with homeless nodes allowed, and the nodes resolved in both halves for the lossy map equation. To see where the methods that keep every node lose agreement, we also compute the AMI on the protected and on the incompletely observed nodes separately. On the protected nodes these methods agree at 0.84--0.94, and on the incompletely observed nodes at 0.48--0.65 at $p = 0.5$ and 0.07--0.40 at $p = 0.3$.

\section{Detection of Incompletely Observed Communities Versus $\lambda$}
\label{app:degraded}

\begin{figure*}[htb]
    \centering
    \includegraphics[width=\linewidth]{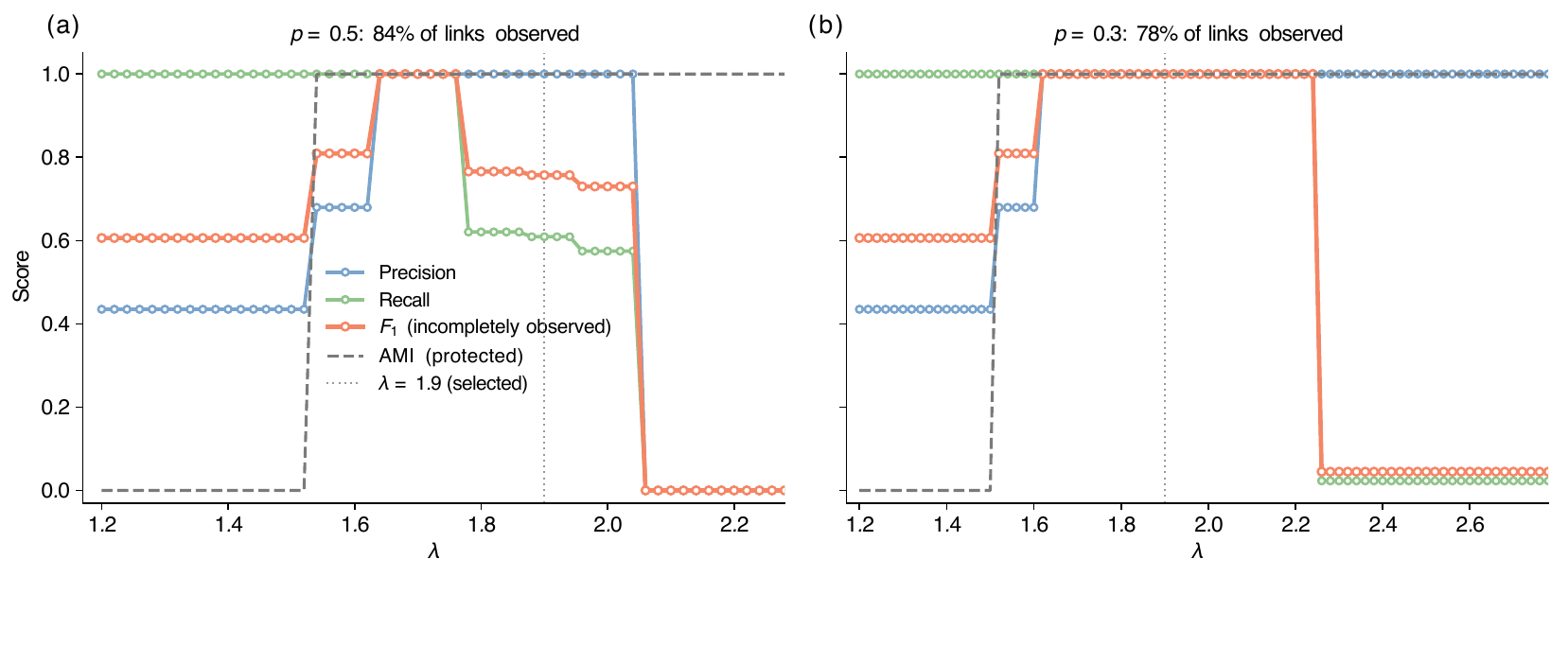}
    \caption{\textbf{Detection of the incompletely observed communities versus $\lambda$} for the network of Figure~\ref{fig:protect_visual}, with links observed with probability (a) $p = 0.5$ and (b) $p = 0.3$ (84\,\% and 78\,\% of all links observed). Precision, recall, and $F_1$ score the unresolved nodes against the nodes of the incompletely observed communities; AMI compares the modules with the planted communities on the protected-community nodes. The dotted line marks the selected $\lambda = 1.90$.}
    \label{fig:degraded_scores}
\end{figure*}

Figure~\ref{fig:degraded_scores} shows how the detection of the incomplete communities in Section~\ref{sec:degrading} depends on $\lambda$. Above the largest $\ell_i/H_i$ of the protected communities, about 1.5, no protected node is unresolved. At $p = 0.5$, all five incomplete communities are unresolved while the protected ones stay resolved for $\lambda \in [1.63, 1.77]$, only the three communities with the fewest observed links for $\lambda \in [1.77, 2.04]$, and none above that. At $p = 0.3$, all five incomplete communities are unresolved for $\lambda \in [1.62, 2.25]$. At the selected $\lambda = 1.90$, precision is 1.00 in both cases, with $F_1 = 0.76$ at $p = 0.5$ and $F_1 = 1.00$ at $p = 0.3$, and AMI $= 1$ on the protected communities.

\section{Protein Interaction Networks}
\label{app:ppi}
This appendix gives the details of the analysis in Section~\ref{sec:ppi}. We describe the data and how we scan $\lambda$, show the levels of the rate--distortion hull for each network, examine which genes are unresolved, and give the full replication results and the independent support for the links.

\subsection{Data and procedure}

The networks come from the HuRI paper repository~\cite{luck2020} (commit 16c57919, \texttt{data/processed}).
HuRI is the union of systematic yeast two-hybrid screens. Lit-BM contains literature-curated binary
interactions supported by at least two pieces of evidence. Lit-all contains every literature-curated pair:
binary pairs with one or more pieces of evidence and non-binary pairs such as co-complex membership.
The union combines HuRI and Lit-BM. Genes are identified by Ensembl gene ids, links are unweighted and undirected, self-interactions are removed, and each network is restricted to its largest connected component (Table~\ref{tab:ppi}). The number of publications per gene is the number of unique PubMed ids in NCBI gene2pubmed, as compiled in the same repository.

We scan $\lambda$ from $1.5$ to $4.0$ in steps of $0.05$ with the best of $10$ trials per grid point
(HuRI, Lit-BM, union), and from $1.5$ to $4.5$ in steps of $0.1$ with $5$ trials for the larger Lit-all.
Each grid point is then rerun once from the best partition at the neighboring grid point, in an upward and a downward pass, and the partition with the lowest $J_\lambda$ is kept. The selection rule is that of Section~\ref{sec:selecting_lambda}.

\begin{table*}
  \centering
  \caption{\textbf{Human protein interaction networks~\cite{luck2020}.} The networks, restricted to their largest connected component, and the group selected by the lossy map equation. Interior groups are the levels of the rate--distortion hull between nothing unresolved and total collapse.}
  \label{tab:ppi}
  \begin{tabular}{lrrrrrcrrr}
        \toprule
        Network & Genes & Links & \multicolumn{1}{c}{Median} & \multicolumn{1}{c}{Median} & Standard & Selected & Interior & Resolved & Resolved \\
         & & & degree & publications & modules & $\lambda$ & groups & genes & modules \\
        \midrule
        HuRI & 8{,}152 & 52{,}036 & 4 & 27 & 361 & [2.93, 3.52] & 5 & 3{,}721 & 45 \\
        Lit-BM & 5{,}582 & 12{,}539 & 2 & 60 & 417 & [2.24, 2.82] & 2 & 1{,}007 & 43 \\
        Lit-all & 14{,}076 & 173{,}471 & 10 & 31 & 369 & [1.96, 2.27] & 9 & 1{,}505 & 20 \\
        Union & 10{,}918 & 64{,}182 & 4 & 33 & 489 & [1.91, 2.28] & 4 & 2{,}219 & 26 \\
        \bottomrule
    \end{tabular}

\end{table*}

\subsection{Ladders}

\begin{figure*}
  \centering
  \includegraphics[width=\textwidth]{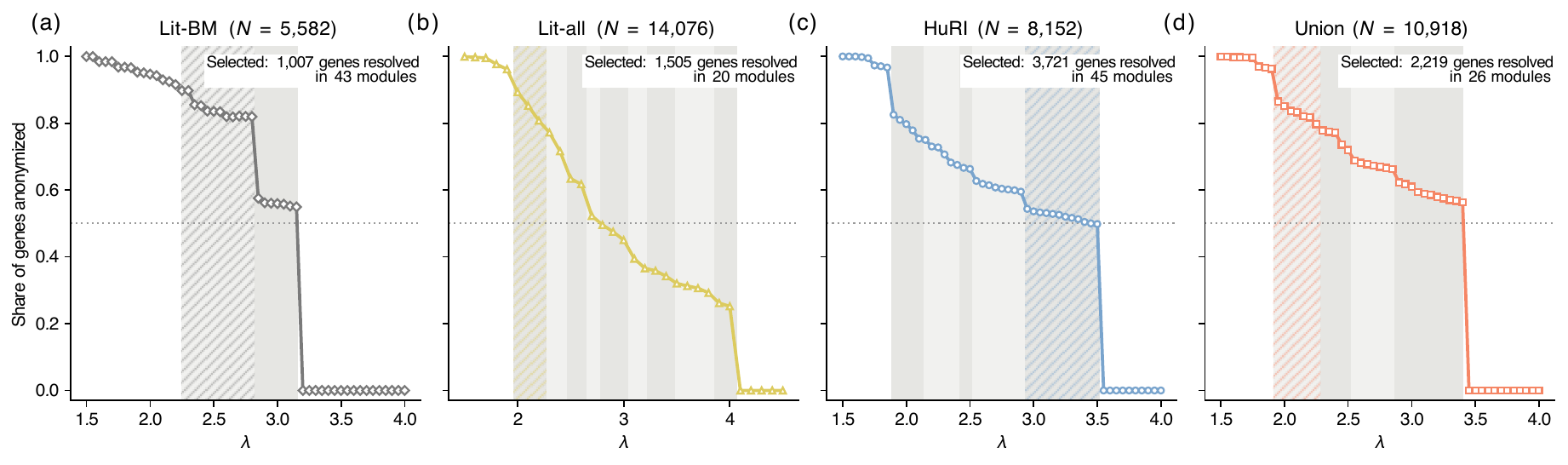}
  \caption{\textbf{Rate--distortion ladders of the protein interaction networks.} Share of genes unresolved versus $\lambda$ in the four protein interaction networks: (a) Lit-BM, (b) Lit-all, (c) HuRI, and (d) the union of HuRI and Lit-BM. Each point is the best partition at a grid point. Gray bands mark the interior groups of the rate-distortion hull, and hatched bands the group chosen by the selection rule. The dotted line marks half of the genes. In Lit-all and the union, the hull consists of many narrow groups of similar width.}
  \label{fig:ppi_ladders}
\end{figure*}

Figure~\ref{fig:ppi_ladders} shows the share of genes unresolved across $\lambda$ for all four
networks. Lit-BM has two interior groups and HuRI five, of which the selected group is the widest
(log-width $0.18$). In the union and in Lit-all, the hull consists of many narrow groups of similar width, with four groups of log-widths 0.10 to 0.18 in the union and nine of log-widths 0.05 to 0.15 in Lit-all. In both, the widest group lies just above the total collapse and leaves 80\,\% and 89\,\% of the genes unresolved. Such a graded ladder has no dominant level, and the selected group can change between runs or between subsets of the data. For such networks we recommend reporting several levels or comparing at matched shares of resolved genes, as below.

\subsection{Who is unresolved}

\begin{figure*}
  \centering
  \includegraphics[width=0.8\textwidth]{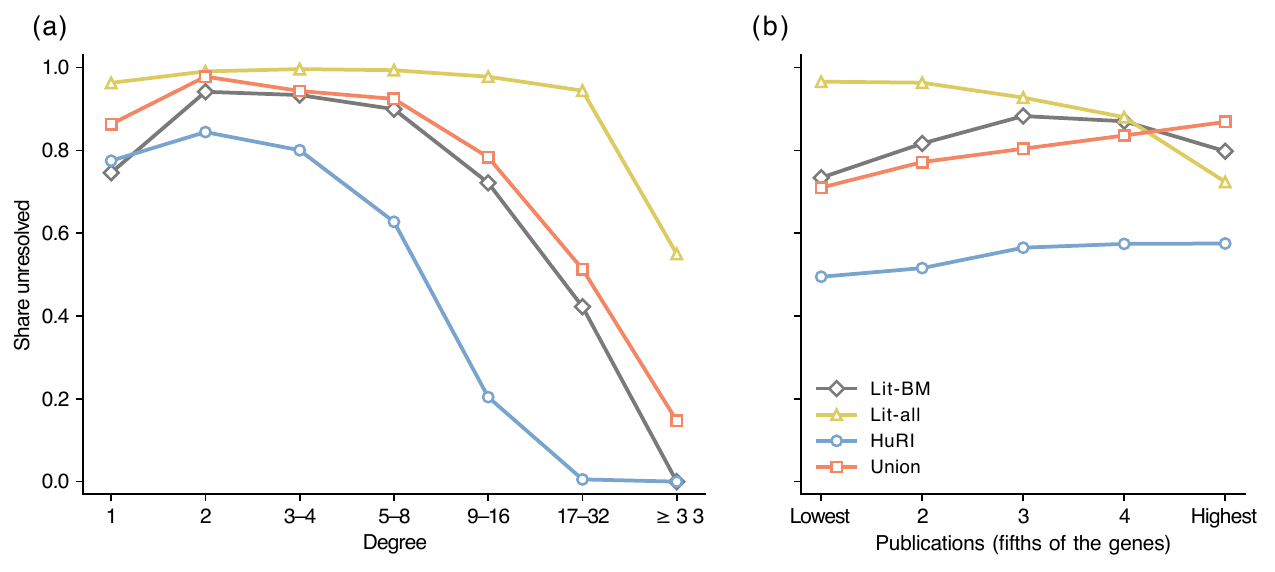}
  \caption{\textbf{Who is unresolved.} Share of genes unresolved at the selected group, (a) by degree and (b) by the number of publications about each gene, in fifths of the genes from least to most studied.}
  \label{fig:ppi_who}
\end{figure*}

Figure~\ref{fig:ppi_who} shows the share of genes unresolved at the selected group by degree and by
the number of publications. In every network, genes with few links are unresolved and genes with many links are resolved. The cut is soft, and a gene with about 5 to 32 links can fall on either side, depending on how densely its neighborhood is connected. Genes with a single link are unresolved less often than genes with two, because a gene attached to a resolved module by its only link stays in that module.

Study effort enters mainly through degree. In the literature networks, degree and publication count are correlated (rank correlation $0.48$ in Lit-BM and $0.55$ in Lit-all), and in Lit-all the share unresolved falls from $97\,\%$ in the least-studied fifth of the genes to $72\,\%$ in the most-studied fifth. In
HuRI the two are uncorrelated ($-0.02$), and the share unresolved is nearly flat across the fifths ($49\,\%$ to $58\,\%$). At equal degree, however, well-studied genes are unresolved somewhat more often: among HuRI genes with $9$ to $16$ links, $13\,\%$, $19\,\%$, and $29\,\%$ from the least- to the most-studied third. The effect is stronger in the union ($33\,\%$, $51\,\%$, and $67\,\%$ for $17$ to $32$ links), where the links of well-studied genes come largely from the sparser curated set.

In HuRI, the unresolved modules are mainly a periphery around the resolved modules. Of the $4{,}431$ unresolved genes, $2{,}110$ have only resolved neighbors, and $33\,\%$ of the link ends at unresolved genes lead to other unresolved genes, against $13\,\%$ if link ends were paired at random. On the resolved genes, the lossy partition agrees with the standard partition at AMI $0.81$ (HuRI) to $0.97$ (Lit-BM). The lossy map equation thus keeps a subset of the modules of the standard map equation and dissolves the others. In HuRI, the $42$ modules of the standard map equation that are mostly resolved have a median size of $20$ and a median mean degree of $7.0$, against $9$ and $4.4$ for the $319$ dissolved ones.

\begin{figure*}[t]
  \centering
  \includegraphics[width=\textwidth]{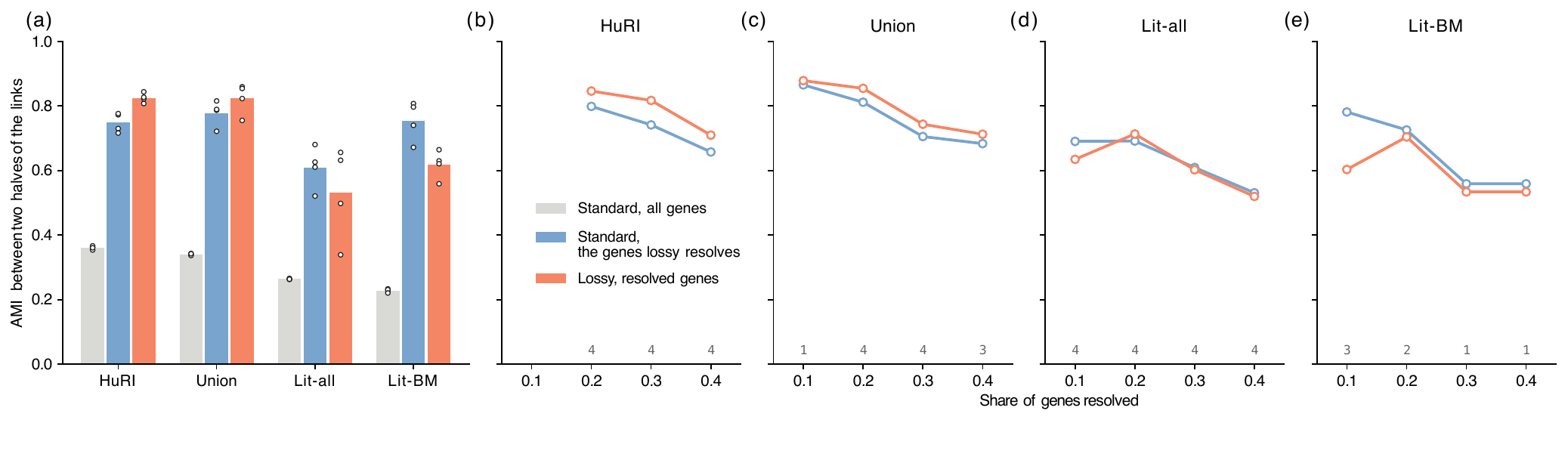}
  \caption{\textbf{Replication of the modules in the four protein interaction networks.} We split the links at random into two halves, run each method on each half, and measure by AMI how well the two partitions agree. (a) At the level the selection rule picks in each half: the lossy map equation on the genes it resolves in both halves (red), the standard map equation on the same genes (blue), and on all genes (gray). Bars are means over four splits, and dots show single splits. (b--e) At a matched share of resolved genes: in each half, the level whose share of resolved genes is closest to the target. The gray line marks the standard map equation on all genes, which does not depend on the share. Small numbers give how many of the four splits contribute to each point.}
  \label{fig:ppi_matched}
\end{figure*}

\subsection{Replication}
\label{app:ppi_replication}

For each network, we split the links at random into two halves of equal size and restrict each half to its largest connected component. We then run the whole procedure on each half, with $\lambda$ from 1.5 to 4.5 in steps of 0.1, three trials, the warm-started passes, and the selection rule, and repeat this for four splits per network. A module supported by many links should appear in both halves, so we measure replication by the AMI between the two partitions on the genes they share. We compute it for (i) the standard partition on all genes, (ii) the lossy partition on the genes resolved in both halves, and (iii) the standard partition on the same genes as (ii) (Figure~\ref{fig:ppi_matched}(a)). Comparing (ii) with (iii) tests whether the lossy map equation partitions the genes it resolves more consistently.

In HuRI, we also run the regularized map equation (strength 1, 10 trials), the stochastic block model, modularity, and OSLOM with and without homeless nodes, as for Table~\ref{tab:methods_LFR}, on the same halves, and compare each on the genes it keeps in both halves (Figure~\ref{fig:ppi}(c)). The regularized map equation puts all eight halves into a single module. Its codelength then equals that of one module, so the collapse is the optimum and not a search failure. At strengths below 0.8, it instead splits the halves into about 350 modules, like the standard map equation, with a similar AMI of 0.35. On the genes the lossy map equation resolves, modularity agrees at 0.81, close to the 0.83 of the lossy map equation, so much of its advantage comes from which genes it resolves. An equally large set of the highest-degree genes in each half replicates at 0.61 under the standard map equation.

The selection rule picks a level in each half on its own, and the two levels can resolve very different numbers of genes. To check that the comparison does not depend on these choices, we repeat it with the levels chosen by their size instead (Figure~\ref{fig:ppi_matched}(b--e)). We fix a target share of resolved genes, for example 0.3, and take in each half the interior group whose share of resolved genes is closest to the target. Both halves then resolve about the same share of the genes, and we compare them as in (ii) and (iii). A ladder has only a few levels, so a half may have no level near the target. We skip a split if either half has no level within 0.08 of the target, and omit a target share if no split remains.

In HuRI and the union, the lossy map equation replicates better than the standard partition of the same genes at every share from 0.2 to 0.4, by 0.05 to 0.08 in HuRI and 0.03 to 0.04 in the union. The advantage does not come from a more stable choice of genes. The sets of resolved genes overlap less between the halves (Jaccard 0.49 in HuRI and 0.53 in the union) than the sets of high-degree genes (0.59 and 0.67), and they differ from the high-degree genes of the same half (Jaccard 0.47 and 0.41).

In Lit-all, the selection rule picks very different levels in the two halves, for example 377 and 5,210 resolved genes in one split. At matched shares, the lossy map equation only ties the standard partition of the same genes, and at a share of 0.1 it falls below it (0.64 against 0.69). Lit-BM, with a median degree of two, is too sparse to split. The resolved sets of the two halves overlap with Jaccard 0.27, and only about 100 genes can be compared.

\subsection{Independent support for the links}

A link inside a resolved module is not necessarily better supported. In the union, $97\,\%$ of the links inside resolved modules come from HuRI. Among the links between unresolved genes, $49\,\%$ come from HuRI and $51\,\%$ from the curated literature. In HuRI, $1.7\,\%$ of the links inside resolved modules are also reported in the literature, against $23\,\%$ of the links between unresolved genes. Only in Lit-all do the resolved modules hold better-supported links: $13\,\%$ of their links are reported in two or more publications, against $9\,\%$ of the links between resolved and unresolved genes and $8\,\%$ of those between unresolved genes. The lossy map equation resolves the densely observed part of a network. Whether that part is also the most reliable depends on how the data were collected.

\end{document}